\documentclass[conference]{IEEEtran}
\IEEEoverridecommandlockouts

\usepackage{amsmath,amssymb}
\usepackage{amsthm}
\newtheorem{remark}{Remark}

\theoremstyle{plain}
\newtheorem{proposition}{Proposition}
\usepackage{graphicx}
\usepackage[caption=false,font=footnotesize]{subfig}
\usepackage{cite}
\usepackage{booktabs}
\usepackage{url}
\usepackage{xcolor}

\usepackage[ruled,vlined]{algorithm2e}

\title{Distance-Aware THz Spectrum and Multi-Path Scheduling for RIS-Assisted 6G V2X Sidelink}
\author{
\IEEEauthorblockN{Zisheng Gong}
\IEEEauthorblockA{
\textit{Electrical and Electronic Engineering}\\
\textit{City University of Hong Kong}\\
\textit{(Dongguan), Dongguan, China}\\
zisheng.gong@cityu-dg.edu.cn}
\and
\IEEEauthorblockN{Tianchen Ma}
\IEEEauthorblockA{
\textit{Electrical and Electronic Engineering}\\
\textit{City University of Hong Kong}\\
\textit{(Dongguan), Dongguan, China}\\
72515856@cityu-dg.edu.cn}
\and
\IEEEauthorblockN{Xuli Chen}
\IEEEauthorblockA{
\textit{Electrical and Electronic Engineering}\\
\textit{City University of Hong Kong}\\
\textit{(Dongguan), Dongguan, China}\\
72516066@cityu-dg.edu.cn}
\and[\hfill\mbox{}\par\mbox{}\hfill]
\IEEEauthorblockN{Yufeng Li}
\IEEEauthorblockA{
\textit{Electrical and Electronic Engineering}\\
\textit{City University of Hong Kong}\\
\textit{(Dongguan), Dongguan, China}\\
72660156@cityu-dg.edu.cn}
\and
\IEEEauthorblockN{Qiaorui Dai}
\IEEEauthorblockA{
\textit{Electrical and Electronic Engineering}\\
\textit{City University of Hong Kong}\\
\textit{(Dongguan), Dongguan, China}\\
72660630@cityu-dg.edu.cn}
\and
\IEEEauthorblockN{Liu Cao}
\IEEEauthorblockA{
\textit{Electrical and Electronic Engineering}\\
\textit{City University of Hong Kong}\\
\textit{(Dongguan), Dongguan, China}\\
liu.cao@cityu-dg.edu.cn}

}

\begin{document}
\maketitle
\begin{abstract}
Terahertz (THz) links offer substantial bandwidth for data-intensive vehicle-to-everything (V2X) services, but frequency-selective absorption and blockage can make a fixed-frequency route fragile. We study an exploratory reconfigurable intelligent surface (RIS)-assisted multi-hop sidelink with two parallel relay paths and two priority traffic classes. A distance- and frequency-dependent channel, including atmospheric gas loss and a shared RIS configuration, couples subband selection, link powers, and path splitting. We formulate one weighted end-to-end (E2E) latency problem and show that, for fixed physical-layer resources, both traffic classes have the same closed-form optimal route split. By enumerating feasible subband combinations and RIS codewords and solving the resulting convex power-allocation subproblems, we obtain the globally optimal resource schedule under the considered model. The simulations use equal occupied spectrum and network power budgets for three baselines. At an 80-m hop spacing, the proposed design lowers mean latency by 8.4\% and 9.4\% for the two traffic classes relative to fixed-spectrum multi-path scheduling. The illustrative result assumes concurrent, spatially isolated routes and motivates measured-channel validation.
\end{abstract}


\section{Introduction}

Vehicle-to-everything (V2X) communications are evolving from periodic safety-message exchanges toward data-intensive cooperative perception, sensor sharing, and coordinated driving. These applications may require vehicles to deliver large perception batches even when roadside infrastructure is unavailable or coverage is intermittent. Cellular sidelink offers a foundation for direct inter-vehicle information exchange~\cite{tr38885,tr37985,cao2022resource}; nevertheless, meeting the data-volume and latency demands of future services motivates exploring wider-band links and flexible relay architectures. Terahertz (THz) communications can provide substantial bandwidth in the low-THz region and have attracted sustained interest as an enabling technology for future ultra-high-rate wireless systems~\cite{ieee802153d,gong2026starmind}. Here, we consider an exploratory THz-enabled V2X relay design, rather than a presently standardized New Radio (NR) THz sidelink interface.

Despite their bandwidth advantage, THz links are highly sensitive to propagation geometry. In addition to free-space spreading, atmospheric absorption varies strongly with frequency, so an apparently attractive subband at one distance may become inefficient over a longer hop. Vehicular measurements around 300~GHz further demonstrate the importance of blockage and deployment-specific propagation effects~\cite{eckhardt2021}. Highly directional transmission can improve the link budget, but beam establishment and processing consume resources that cannot be ignored in short-latency data delivery~\cite{10778418,cao2026hierarchical}. Consequently, neither the shortest relay path nor a fixed set of nominally wide THz subbands necessarily yields the lowest end-to-end (E2E) completion time.

Prior work has investigated distance-aware THz bandwidth allocation and waveform adaptation~\cite{han2016,liu2026phylayermodelingthroughputdrivenadaptation}, while vehicular channel-aware spectrum learning and channel-dependent multi-hop routing have addressed important access and connectivity challenges~\cite{navade2025}. In parallel, low-latency multi-path V2X forwarding has shown the benefit of distributing traffic among alternative relay paths. Reconfigurable intelligent surface (RIS) technology provides an additional means of improving a weak THz link through controllable reflection~\cite{wu2021}. However, these lines of work do not directly resolve the particular E2E scheduling question considered here: when multiple hops have different frequency-dependent losses, how should a common THz spectral window, the traffic fractions on parallel routes, and the power budget be coordinated? A shared RIS also introduces a practical coupling, because simultaneously served links cannot each assume an independently programmable full-surface state.

Motivated by these challenges, we investigate RIS-assisted multi-hop multi-path THz V2X transmission, where a common subband set, a shared RIS codeword, and link transmit powers are coordinated with the traffic fractions of two priority classes. The main contributions are summarized as follows. First, we establish a distance- and frequency-dependent E2E transmission model that incorporates atmospheric absorption, direct-link blockage, shared RIS assistance, and per-hop alignment overhead. Second, we formulate a weighted E2E latency minimization problem, characterize its non-convexity, and derive a closed-form optimal traffic-splitting solution for fixed physical-layer resources. The resulting continuous power-allocation problem is further transformed into an equivalent convex formulation using second-order cone constraints. Third, we develop a convex-aided resource optimization framework combining finite subband/RIS-codeword enumeration with convex power allocation. Simulations against single-path, path-selection, and fixed-band multi-path benchmarks demonstrate the benefits of path diversity and reveal increasing advantages of THz frequency adaptation at larger hop spacings.

\section{System Architecture}

\begin{figure}[t]
\centering
\includegraphics[width=1.0\columnwidth]{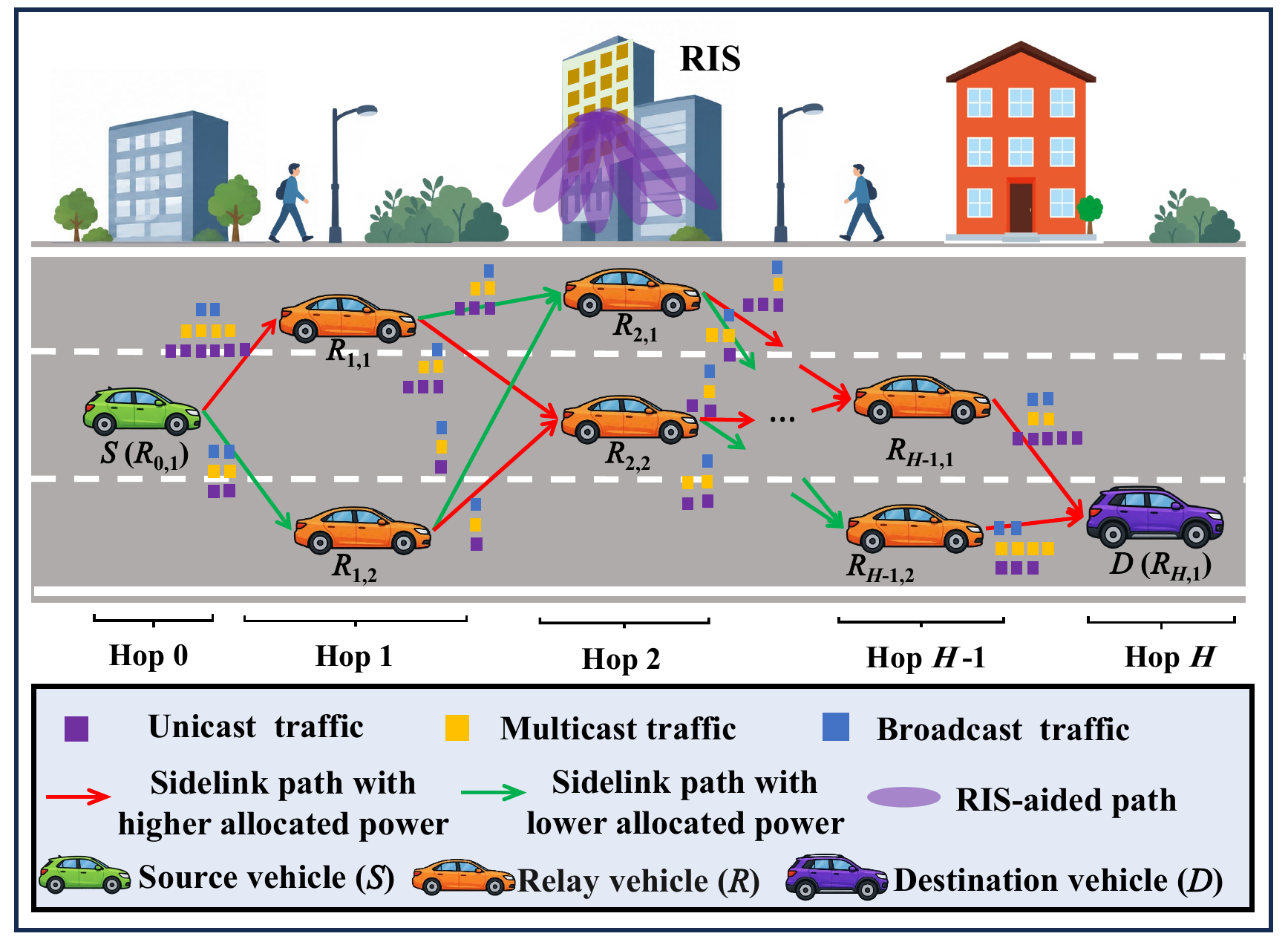}
\caption{RIS-Assisted E2E Multi-Hop Multi-Path THz V2X Architecture.}
\label{fig:framework}
\end{figure}

As illustrated in Fig.~\ref{fig:framework}, we consider a RIS-assisted E2E multi-hop multi-path transmission architecture for THz-enabled 6G V2X communications. The network consists of a source vehicle $S$, a destination vehicle $D$, and multiple intermediate relay vehicles that establish candidate forwarding paths between $S$ and $D$. 

Let $\mathcal B=\{1,\ldots,B\}$ denote the set of available E2E paths, where $\mathcal L_b$ represents the set of wireless links along path $b\in\mathcal B$. We consider a general $H$-hop forwarding architecture, where all candidate paths have the same number of hops, i.e., $|\mathcal L_b|=H$, $\forall b\in\mathcal B$. A roadside RIS is deployed to enhance the propagation conditions of selected vehicle-to-vehicle (V2V) links, particularly those experiencing severe attenuation or blockage in the THz band.

The source vehicle simultaneously handles heterogeneous V2X traffic, denoted by $\mathcal{Q}=\{1,\ldots,Q\}$, with different data volumes and service priorities. Let $S_q$ denote the data size of traffic type $q$. To exploit path diversity, each traffic type is distributed among the available E2E paths according to the splitting ratio $\alpha_{q,b}\in[0,1]$, satisfying $\sum_{b\in\mathcal{B}}\alpha_{q,b}=1$. Traffic assigned to different paths can be transmitted concurrently, while packets along each path are forwarded through successive relay links. We assume sufficient directional isolation between concurrently active paths, such that inter-path interference is negligible. Higher-priority traffic is served before lower-priority traffic on each path.

Unlike conventional fixed-frequency transmission, THz links experience frequency- and distance-dependent propagation losses. Accordingly, a centralized controller jointly determines: 1) the traffic-splitting ratios among candidate E2E paths; 2) the common set of active THz subbands and the transmit-power allocation for individual links; and 3) the RIS beam configuration selected from a finite codebook. Since the RIS is physically shared, only one beam configuration is applied during each scheduling block, rather than independently optimizing the entire surface for different links. The selected subbands can be spatially reused by concurrent paths, and the scheduling decisions are updated according to the available link states. The objective is to minimize the weighted E2E traffic completion latency while satisfying the network-wide transmit-power and spectrum constraints. The THz data links are considered with abstracted control signaling, without assuming an already standardized NR THz sidelink interface.

\section{System Model}
\subsection{Distance- and Frequency-Dependent THz Channel}
The available THz spectrum is divided into candidate subbands indexed by $n\in\mathcal N$, where subband $n$ has center frequency $f_n$ and bandwidth $W$. A scheduling block activates exactly $K$ subbands. For a V2V link $\ell$ of length $d_\ell$, the direct-channel amplitude on subband $n$ is modeled as
\begin{equation}
|h^{\mathrm d}_{\ell,n}| =
\sqrt{G_t(f_n)G_r(f_n)}
\frac{c_0}{4\pi f_n d_\ell}
10^{-A_g(f_n,d_\ell)/20}z_\ell b_\ell,
\label{eq:direct_channel}
\end{equation}
where $c_0$ is the speed of light; $G_t(f_n)$ and $G_r(f_n)$ are linear antenna power gains; and $z_\ell$ and $b_\ell$ account for shadowing and blockage in the amplitude domain, respectively. The atmospheric-gas attenuation $A_g(f_n,d_\ell)$ is specified in dB and includes the frequency-dependent absorption over the propagation distance. It is evaluated using the gaseous-attenuation model in ITU-R P.676-13~\cite{iturp676}. Unlike a frequency-flat path-loss approximation, \eqref{eq:direct_channel} allows different subbands to exhibit different losses even over the same vehicular hop. The antenna gains may also vary with frequency if the physical apertures are fixed.

For an RIS-assisted link, let $d_{\ell,R}^{(1)}$ and $d_{\ell,R}^{(2)}$ be the distances from the transmitter to the RIS and from the RIS to the receiver~\cite{11563497}. The RIS uses a finite codebook $\mathcal C$ of blockwise beam states. When codeword $c\in\mathcal C$ is steered toward a designated RIS-assisted link $\ell$, we use the following idealized coherent-reflection amplitude:
\begin{align}
|h^{\mathrm r}_{\ell,n}(c)|
&=\frac{\eta M\sqrt{G_t(f_n)G_r(f_n)}}
{d_{\ell,R}^{(1)}d_{\ell,R}^{(2)}}
\left(\frac{c_0}{4\pi f_n}\right)^2
10^{-A_g^{\mathrm r}(f_n)/20},
\label{eq:ris_channel}
\end{align}
where $M$ is the number of idealized RIS cells, $0<\eta\leq1$ represents effective coherent efficiency, and $A_g^{\mathrm r}(f_n)$ is the sum of gas losses on the two RIS segments. This aperture-scaling expression is an optimistic link abstraction rather than a calibrated electromagnetic model; in particular, near-field coupling, element patterns, phase quantization, and frequency-dependent hardware response are not explicitly resolved. We retain it to isolate the cross-layer scheduling mechanism and make the RIS-assisted gain model transparent.

For the link selected by codeword $c$, we assume ideal phase alignment between its direct and reflected components. The effective power gain is consequently
\begin{equation}
g_{\ell,n}(c)=
\begin{cases}
\bigl(|h^{\mathrm d}_{\ell,n}|+|h^{\mathrm r}_{\ell,n}(c)|\bigr)^2,
&\ell\text{ is steered by }c,\\
|h^{\mathrm d}_{\ell,n}|^2,&\text{otherwise}.
\end{cases}
\label{eq:effective_gain}
\end{equation}

One common $c$ is applied across the block. Hence, the RIS cannot provide independently optimized coherent reflection to multiple simultaneously active links. Since both paths are assumed spatially isolated, their signal-to-interference-plus-noise ratios reduce to signal-to-noise ratios under the present model.

\subsection{Subband Selection and Link Throughput}
Let $x_n\in\{0,1\}$ indicate whether candidate subband $n$ is active, subject to $\sum_{n\in\mathcal N}x_n=K$. The same active set $\mathbf x$ is reused by every active V2V link. We allocate total power $p_\ell$ to link $\ell$ and distribute it uniformly over the $K$ selected subbands. With noise power spectral density (PSD) $N_0$ and linear receiver noise factor $F$, the achievable rate is
\begin{equation}
R_\ell(\mathbf x,\mathbf p,c)=
\sum_{n\in\mathcal N}x_nW\log_2\!\left(
1+\frac{p_\ell g_{\ell,n}(c)}{KN_0WF}
\right),
\label{eq:link_rate}
\end{equation}
where $\mathbf p=\{p_\ell\}$ is the power-allocation vector. Equation~\eqref{eq:link_rate} assumes capacity-based coding on each subband and neglects inter-route interference, finite-blocklength loss, and radio frequency (RF)-front-end restrictions on noncontiguous subband aggregation. These assumptions are imposed consistently on all compared policies. In particular, selecting $K$ subbands always occupies $KW$~Hz; simultaneous spatial reuse is not counted as additional occupied spectrum.

\subsection{Route Airtime and Priority Completion}
The service time of a batch over a route is determined by the rates of all its forwarding hops. For link-disjoint route $b$, define the airtime coefficient and the equivalent route rate as
\begin{equation}
A_b(\mathbf x,\mathbf p,c)=
\sum_{\ell\in\mathcal L_b}\frac{1}{R_\ell},
\vspace{-0.1cm}
\label{eq:route_rate}
\vspace{-0.1cm}
\end{equation}
\begin{equation}
    C_b=A_b^{-1},
    \vspace{-0.1cm}
\end{equation}
where $A_b$ has units of seconds per bit and represents the total serialized store-and-forward airtime over $H$ hops. A fixed alignment and processing overhead $\tau$ is incurred per hop and shared by both traffic classes within each scheduling block~\cite{10778418}. Under strict-priority scheduling, class 1 is served before class 2 on each path. Accordingly, their completion times on route $b$ are given by
\begin{align}
T_{1,b}
&=H\tau+\alpha_{1,b}S_1A_b,\\
T_{2,b}
&=H\tau+
(\alpha_{1,b}S_1+\alpha_{2,b}S_2)A_b.
\end{align}

The overall E2E completion time of each class is set by its slower active route, i.e., $T_q=\max_{b\in\mathcal B}T_{q,b}$. It is a conservative serialized-airtime abstraction; pipeline forwarding, queue dynamics, and mobility-driven beam retraining within a block are outside the current model. Since both routes are evaluated within the same block, $\tau$ is treated as common to all candidate policies.

\section{Problem Formulation}

\subsection{Weighted E2E Latency Minimization}

We minimize the weighted E2E completion latency by jointly optimizing the traffic-splitting ratios $\boldsymbol{\alpha}=\{\alpha_{q,b}\}$, the common subband selection $\mathbf{x}=\{x_n\}$, the link-power vector $\mathbf{p}=\{p_\ell\}$, and the shared RIS codeword $c$. For the two priority classes, let $w_q>0$ and $w_1+w_2=1$. Introducing auxiliary completion-time variables $t_1$ and $t_2$, the optimization problem is formulated as
\begin{subequations}
\label{prob:thz_joint}
\begin{align}
\mathrm{(P1)}\quad
\min_{\boldsymbol{\alpha},\mathbf{x},\mathbf{p},c,\mathbf{t}}\quad
& w_1t_1+w_2t_2 \label{prob:thz_obj}\\
\text{s.t.}\quad
&t_1 \ge H\tau+\alpha_{1,b}S_1A_b,
&\forall b,
\label{prob:thz_t1}\\
&t_2 \ge H\tau+
(\alpha_{1,b}S_1+\alpha_{2,b}S_2)A_b,
&\forall b,
\label{prob:thz_t2}\\
& \sum_{b\in\mathcal B}\alpha_{q,b}=1,\quad
\alpha_{q,b}\ge0,\ \forall q,b,
\label{prob:thz_alpha}\\
& \sum_{n\in\mathcal N}x_n=K,\quad x_n\in\{0,1\},
\label{prob:thz_x}\\
& \sum_{\ell\in\mathcal L}p_\ell\le P_{\mathrm{tot}},\quad
p_\ell\ge0,\quad c\in\mathcal C,
\label{prob:thz_p}
\end{align}
\end{subequations}
where $\mathcal L=\bigcup_{b\in\mathcal B}\mathcal L_b$. Constraints \eqref{prob:thz_t1}-\eqref{prob:thz_t2} characterize strict-priority completion times, while \eqref{prob:thz_alpha}-\eqref{prob:thz_p} impose flow conservation, common subband selection, and network-wide power and RIS limitations.

\begin{remark}
     Problem (P1) is nonconvex. First, the binary subband indicators in \eqref{prob:thz_x} and the finite RIS codebook in \eqref{prob:thz_p} introduce discrete decisions. Second, the route completion times contain products of the traffic fractions and inverse-rate terms, $\alpha_{q,b}/R_\ell(\mathbf p)$, which are not jointly convex in traffic splitting and power. Unlike interference-coupled RIS designs, however, the present spatially isolated THz model admits an exact convex power-allocation subproblem once the subbands and RIS codeword are fixed. This structure is exploited below.   
\end{remark}

\begin{proposition}
    For fixed $(\mathbf{x},\mathbf{p},c)$, positive
route rates $C_b=A_b^{-1}$, and an identical
number of hops $H$ across all paths, the optimal
splitting fractions for both classes are
\begin{equation}\label{eq:thz_opt_split}
\alpha_{1,b}^{\star}=\alpha_{2,b}^{\star}
=\frac{C_b}{\sum_{j\in\mathcal B}C_j},
\quad \forall b\in\mathcal B.
\end{equation}
\end{proposition}

\begin{proof}
    For nonnegative route loads $v_b$ satisfying $\sum_b v_b=V$, we have $\max_b A_bv_b\ge V/(\sum_b C_b)$, with equality when $v_b=VC_b/(\sum_j C_j)$. Applying this bound to the class-1 load $V=S_1$ and the cumulative class-2 load $V=S_1+S_2$ gives \eqref{eq:thz_opt_split}, which attains both lower bounds simultaneously. Since $w_1,w_2>0$, it minimizes their weighted completion times.
\end{proof}

\subsection{Convex-Aided Joint Resource Optimization}

By Proposition 1, the optimized weighted latency reduces to
\begin{equation}\label{eq:thz_equiv_obj}
J=H\tau+
\frac{w_1S_1+w_2(S_1+S_2)}
{\sum_{b\in\mathcal B}C_b}.
\end{equation}
Thus, minimizing $J$ is equivalent to maximizing $\sum_b C_b$. We enumerate the $\binom{|\mathcal N|}{K}$ feasible subband sets and the shared RIS codewords in $\mathcal C$. For each fixed $(\mathbf x,c)$, the remaining power-allocation problem admits an exact convex reformulation.

Let $\mathcal L_b=\{\ell_{b,1},\ldots,\ell_{b,H}\}$
denote the ordered hops of route $b$, where
$H$ is the common number of hops across all paths. Introduce auxiliary link rates $r_{b,k}$ and intermediate route rates $v_{b,k}$, initialized by $v_{b,1}=r_{b,1}$. Since $C_b$ equals the repeated parallel sum of its hop rates, we formulate
\begin{subequations}
\label{prob:thz_convex}
\begin{align}
\mathrm{(P2)}\quad
\max_{\mathbf p,\mathbf r,\mathbf v}\quad
&\sum_{b\in\mathcal B}v_{b,H}
\label{prob:thz_convex_obj}\\
\text{s.t.}\quad
&0\le r_{b,k}\le R_{\ell_{b,k}}(\mathbf x,\mathbf p,c),
\ \forall b,k, \label{prob:thz_convex_rate}\\
&v_{b,1}=r_{b,1},\quad v_{b,k}\ge0,\ \forall b,k,
\label{prob:thz_convex_v}\\
&\left\|\begin{bmatrix}
v_{b,k-1}-r_{b,k}\\ 2v_{b,k}
\end{bmatrix}\right\|_2 \nonumber\\
&\le v_{b,k-1}+r_{b,k}-2v_{b,k},
\quad k=2,\ldots,H,
\label{prob:thz_convex_soc}\\
&\sum_{\ell\in\mathcal L}p_\ell\le P_{\mathrm{tot}},
\quad p_\ell\ge0.
\label{prob:thz_convex_power}
\end{align}
\end{subequations}

Indeed, for nonnegative $a,b,z$, the second-order cone constraint $\|[a-b,\,2z]^{\mathsf T}\|_2\le a+b-2z$ is equivalent to $z\le ab/(a+b)$, with its continuous extension at $a=b=0$. Recursively applying this relation makes $v_{b,H}$ a tight lower bound on $C_b$ at the optimum. For fixed $(\mathbf x,c)$, the rate $R_\ell$ in (4) is concave in $p_\ell$; hence \eqref{prob:thz_convex_rate} is a convex hypograph constraint, while \eqref{prob:thz_convex_soc} is a second-order cone constraint. Therefore, (P2) is a convex program.

Algorithm~\ref{alg:thz_convex} summarizes the proposed discrete enumeration and convex power optimization. Each candidate is solved to convex-solver accuracy, and the optimal traffic fractions are reconstructed using \eqref{eq:thz_opt_split}. Since the discrete combinations are checked, the procedure finds the global optimum of the specified interference-free, finite-codebook model up to numerical accuracy. The required number of convex solves is $\binom{|\mathcal N|}{K}|\mathcal C|$.

\begin{algorithm}[t]
\caption{Enumeration-Based Joint THz Resource Optimization}
\label{alg:thz_convex}
\KwIn{$\mathcal N$, $K$, $\mathcal C$, $P_{\mathrm{tot}}$,
link gains $\{g_{\ell,n}(c)\}$}
\KwOut{$\boldsymbol\alpha^\star,\mathbf x^\star,
\mathbf p^\star,c^\star$}

$J_{\mathrm{best}}\leftarrow+\infty$\;

\ForEach{$\mathbf x\in\mathcal X_K=
\{\mathbf x\in\{0,1\}^{|\mathcal N|}:
\sum_n x_n=K\}$}{
  \ForEach{$c\in\mathcal C$}{
    Solve convex (P2) via CVX;
    obtain $\mathbf p$ and $\{v_{b,H}\}$\;

    $\alpha_{q,b}\leftarrow
    v_{b,H}/\sum_j v_{j,H}$,
    $\forall q,b$\;

    $J\leftarrow H\tau+
\dfrac{w_1S_1+w_2(S_1+S_2)}
{\sum_b v_{b,H}}$\;

    \If{$J<J_{\mathrm{best}}$}{
      $J_{\mathrm{best}}\leftarrow J$\;

      $(\boldsymbol\alpha^\star,
      \mathbf x^\star,\mathbf p^\star,c^\star)
      \leftarrow
      (\boldsymbol\alpha,\mathbf x,\mathbf p,c)$\;
    }
  }
}
\Return{$\boldsymbol\alpha^\star,
\mathbf x^\star,\mathbf p^\star,c^\star$}\;
\end{algorithm}

\section{Simulation Results}

\begin{table}[!t]
\small
\centering
\caption{Main simulation parameters}
\label{tab:sim_params}
\footnotesize
\setlength{\tabcolsep}{3pt}
\renewcommand{\arraystretch}{1.10}
\begin{tabular}{@{}p{0.42\columnwidth}p{0.51\columnwidth}@{}}
\hline
\textbf{Parameter} & \textbf{Value} \\
\hline
E2E forwarding topology & Two parallel paths, three hops \\
Candidate THz frequencies & 275, 290, 305, 325 GHz \\
Active subbands / width & $K=2$; $W=1$ GHz per subband \\
Fixed-band reference & 305 and 325 GHz \\
Hop spacing / route offset & 20-80 m / $\pm10$ m \\
Total transmit-power budget & $P_{\mathrm{tot}}=0.30$ W \\
Noise PSD / noise figure & $-174$ dBm/Hz / 7 dB \\
Terminal antenna gain & 18 dBi at 300 GHz
\\
RIS elements / efficiency & $256\times256$ / $\eta=0.6$ \\
RIS codebook / height & 2 shared states / 6 m \\
Atmospheric conditions & $20^\circ$C, 101325 Pa, 7.5 g/m$^3$ \\
Shadowing / blockage & 2 dB; $p_{\mathrm{blk}}=0.12$, 12-dB loss \\
Traffic sizes / weights & (0.5, 2) MB / $(0.5,0.5)$ \\
Alignment overhead & $\tau=0.08$ ms/hop \\
CDF spacing / samples & 45 m / 240 channel realizations \\
Distance-sweep samples & 80 realizations per spacing \\
\hline
\end{tabular}
\end{table}

\begin{figure}[t]
    \centering
    \subfloat[Traffic 1\label{fig:traffic1}]{
        \includegraphics[width=0.47\columnwidth]{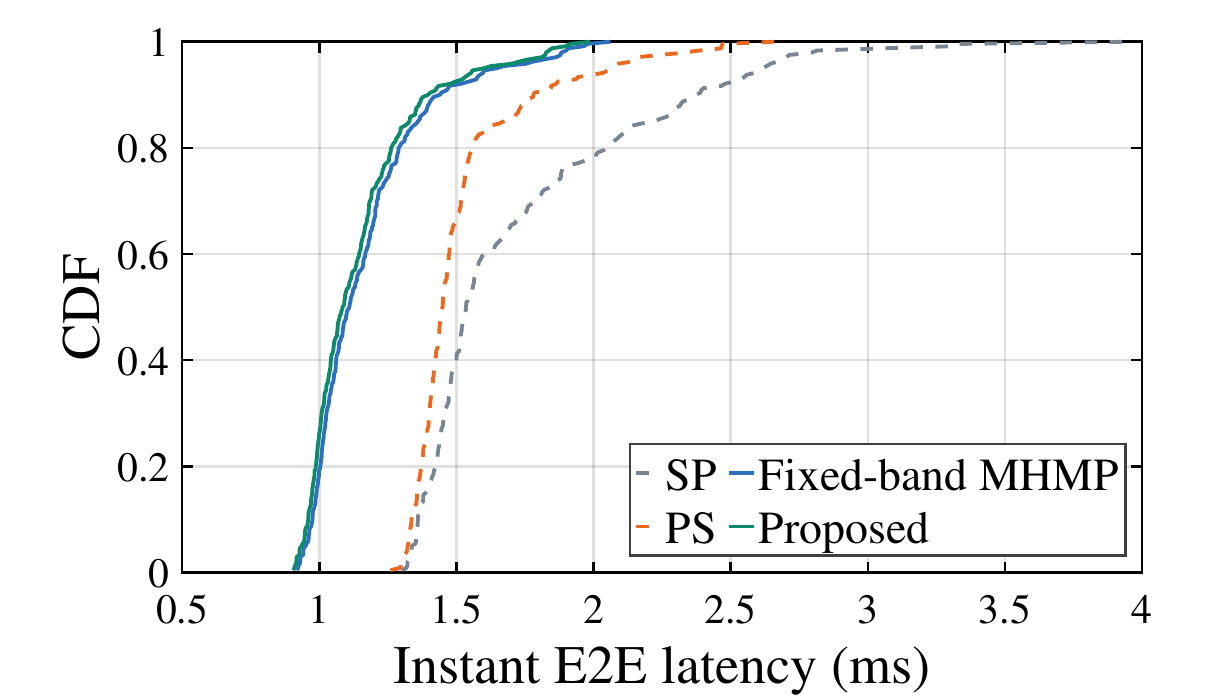}
    }
    \hfill
    \subfloat[Traffic 2\label{fig:traffic2}]{
        \includegraphics[width=0.47\columnwidth]{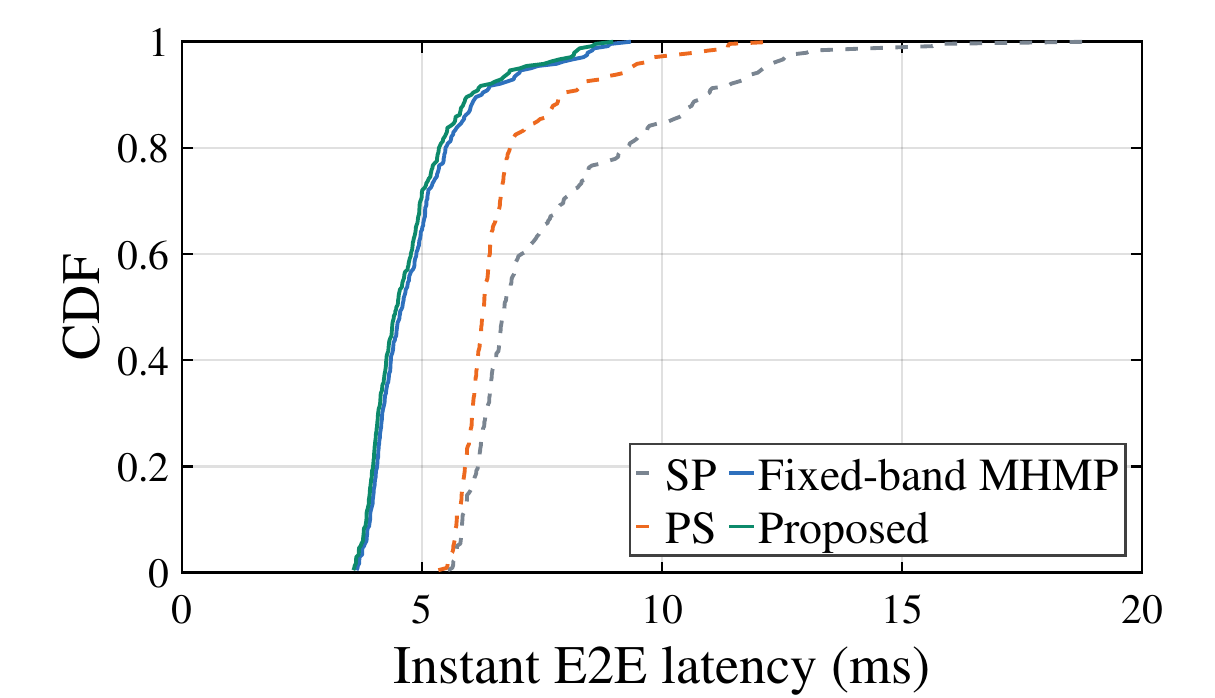}
    }
    \caption{Instant E2E latency CDF.}
    \label{fig:Learning}
\end{figure}

\begin{figure}[!t]
    \centering
    \subfloat[Traffic 1\label{fig:MT1}]{
        \includegraphics[width=0.47\columnwidth]{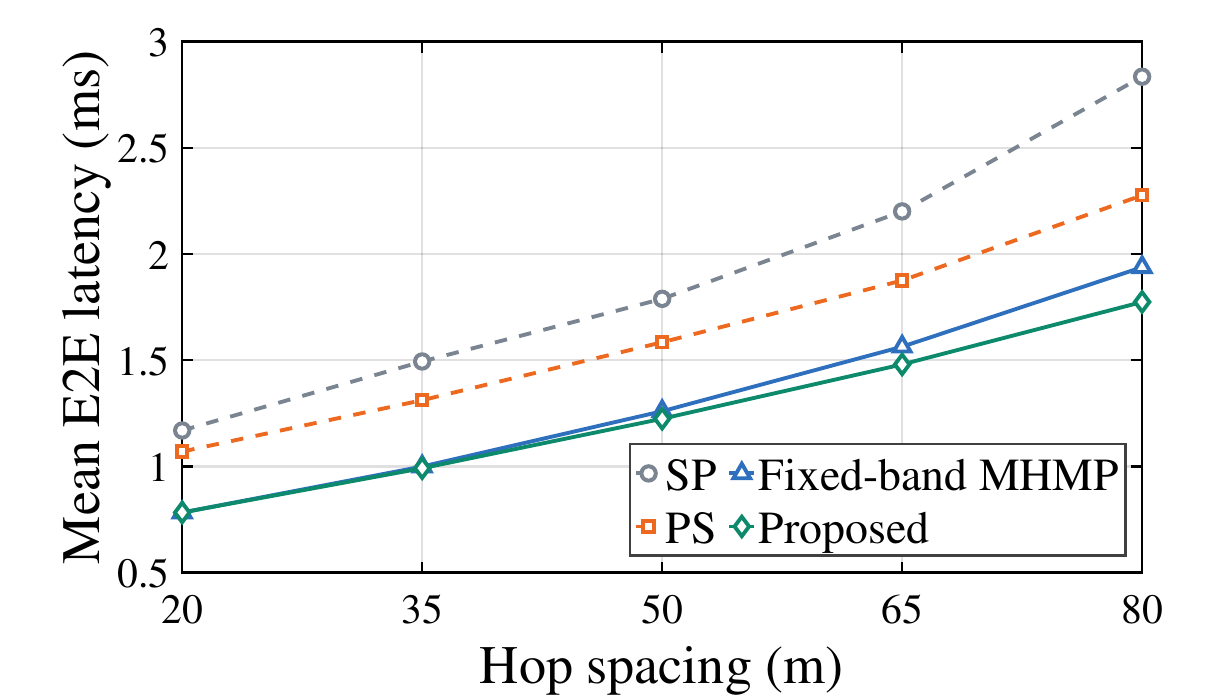}
    }
    \hfill
    \subfloat[Traffic 2\label{fig:MT2}]{
        \includegraphics[width=0.47\columnwidth]{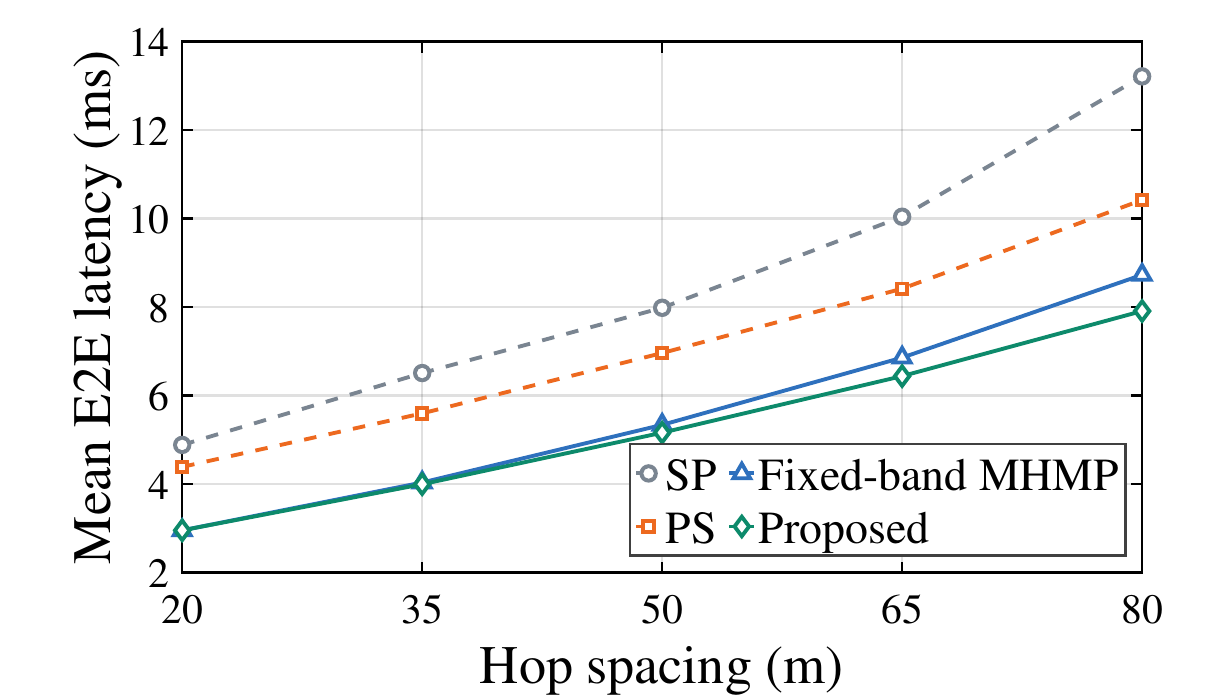}
    }
    \caption{Average E2E performance: mean latency versus hop spacing.}
    \label{fig:performance}
\end{figure}

We evaluate the proposed convex-aided THz resource-scheduling framework through MATLAB simulations. As summarized in Table~\ref{tab:sim_params}, two spatially isolated three-hop paths connect the source and destination vehicles. Four candidate THz subbands are considered, of which two 1-GHz subbands are simultaneously activated. The propagation model accounts for frequency-dependent gaseous attenuation, lognormal shadowing, and random direct-link blockage. One RIS codeword is shared within each scheduling block. The optimization enumerates feasible subband pairs and RIS states, solves the corresponding convex power-allocation subproblem, and recovers traffic fractions from the closed-form expression. All methods are evaluated over the same channel realizations and under identical occupied-spectrum and network-wide power budgets.

Three benchmarks are considered: \emph{Single-Path (SP)}, which always uses a fixed relay path; \emph{Path Selection (PS)}, which selects the better path in each block; and \emph{Fixed-band Multi-Hop Multi-Path (MHMP)}, which optimizes power and traffic splitting with the 305/325-GHz subband pair. Both single-path benchmarks use the same fixed subband pair, while all schemes may select an RIS state from the same codebook. The proposed method further optimizes the common subband pair. Thus, SP/PS versus Fixed-band MHMP indicates the benefit of concurrent multi-path forwarding, whereas Fixed-band MHMP versus the proposed method isolates the effect of adaptive THz frequency selection.

Fig.~\ref{fig:Learning} presents  the empirical cumulative distribution functions (CDFs) of instant E2E completion latency for the two traffic classes at a 45-m nominal hop spacing. Both multi-path schemes shift the latency distributions substantially to the left relative to SP and PS, because traffic can be distributed across the two available routes rather than being limited by one bottleneck path. The proposed method gives a further, though comparatively small, reduction relative to Fixed-band MHMP for both classes. This behavior indicates that path diversity provides the dominant gain at this spacing, while frequency adaptation offers an additional improvement. Each CDF is computed from 240 paired channel realizations, including blocked-link cases.

Fig.~\ref{fig:performance} shows the average E2E completion latency as
the nominal hop spacing increases from 20 to 80 m.
The latency generally rises with distance for all
methods. The proposed method remains no worse than
the fixed-band multi-path benchmark, and their
separation becomes more evident at larger spacings,
especially near 65-80 m. At 80 m, the proposed
method reduces the mean E2E latency by 8.4\% and
9.4\% for traffic classes 1 and 2, respectively,
compared with Fixed-band MHMP. Longer THz links
experience more pronounced frequency-dependent
attenuation, making the same fixed spectral window
less suitable across different hops. Adaptive
selection can avoid unfavorable subbands while
maintaining optimized power allocation and path
splitting. These trends support the benefit of
distance-aware joint scheduling under the assumed
shared-RIS model and negligible inter-path
interference; they do not establish performance
under measured vehicular channels or practical
RIS hardware.

\section{Conclusion}
This paper investigated distance-aware resource scheduling for RIS-assisted multi-hop multi-path THz V2X transmission. We formulated a weighted E2E latency minimization problem involving traffic splitting, common subband selection, link powers, and a shared RIS codeword. By deriving the closed-form optimal traffic split and an equivalent convex power-allocation formulation, we developed an enumeration-based convex-aided optimization algorithm. Simulation results showed that multi-path forwarding reduces E2E latency, while adaptive THz subband selection provides additional benefits that become more evident at longer hop distances. Future work will consider measured vehicular THz channels, practical RIS hardware, inter-path interference, and mobility-dependent beam-management overhead.

\bibliographystyle{IEEEtran}
\bibliography{References}
\end{document}